\documentclass[
    aip,
    jcp,
    reprint,
    amsmath,
    amssymb
]{revtex4-2}

\usepackage[T1]{fontenc}
\usepackage{graphicx}
\usepackage{booktabs}
\usepackage{placeins}
\usepackage{bm}
\usepackage{capt-of}
\usepackage{hyperref}

\newcommand{\SC}{\mathrm{SC}}
\newcommand{\CA}{\mathrm{CA}}

\begin{document}


\title{How Accurate Is the Semiclassical Expansion to First Order in Planck’s Constant for the Energy Far from the Classical Limit?} 

\author{Cody H. Woods}
\affiliation{Department of Physics and Engineering Physics,
Tulane University, New Orleans, Louisiana 70118, USA}
\author{Griffin Barnett}
\affiliation{Department of Physics and Engineering Physics,
Tulane University, New Orleans, Louisiana 70118, USA}
\author{John P. Perdew}
\affiliation{Department of Physics and Engineering Physics,
Tulane University, New Orleans, Louisiana 70118, USA}
\date{\today}

\begin{abstract}
An expansion about the classical limit can remain surprisingly accurate despite substantial quantum effects. We investigate the accuracy of the semiclassical ground-state energy through first order in Planck’s constant $\hbar$ for jellium, a system of electrons neutralized by a positive background of uniform density $n=\frac{3}{4\pi r_s^3}$ with Wigner-Seitz radius $r_s$. The approximation consists of the classical bcc Madelung energy of the Wigner crystal and the harmonic zero-point energy. Comparison with Ceperley and Alder’s parametrization of their diffusion Monte Carlo energies gives only modest errors for $r_s \geq 1$, a range that includes not only low but also valence-electron densities. Agreement improves at lower densities, although the Ceperley-Alder parametrization does not reproduce the exact crystal expansion coefficients. Including the leading anharmonic term reduces the mean absolute deviation at very low densities. We scale the many-electron wavefunction and energy at $r_s=1$, which gives an effective Planck constant $\hbar=r_s^{-1/2}$ for $r_s\geq1$. This relates the low-density jellium expansion to the analogous expansion for exactly-solvable harmonium (two electrons in a harmonic oscillator potential). For harmonium at $\omega=0.373$, the error of the classical-plus- harmonic approximation remains below $5\%$ of the zero-point contribution over the sampled range extending from $\hbar=0$ to the physical value 1. A separate calculation for symmetry-preserving two-electron harmonium densities finds that the ratio of exact to local-density exchange decreases from a strict upper bound toward zero as $\hbar \rightarrow 0$. 
\end{abstract}

\maketitle 


\section{Introduction}
How far from the classical limit is a semiclassical expansion useful? We can directly answer this question by considering a system of Coulomb-interacting electrons in a smooth confining potential. We vary the coefficient of the kinetic operator while keeping the potential fixed. For one electron in a harmonic external potential, this expansion truncates exactly at first order in Planck’s constant. For two-electron harmonium, retaining the first two terms in the expansion about the classical minimum gives a remarkably accurate ground-state energy \citep{Woods2026}.
\begin{equation}
 E(\hbar)=a+b\hbar+O(\hbar^2),\qquad \hbar \longrightarrow0.\label{eq:generic}
\end{equation}
Here, $a$ is the classical minimum, and $b\hbar$ is the vibrational zero-point energy in the harmonic approximation. Throughout the paper, $\hbar$ denotes a dimensionless Planck parameter. For harmonium, varying $\hbar$ changes the kinetic operator $-\hbar^2 \sum_i\nabla_i^2 /2$ at fixed potential, with $\hbar=1$ corresponding to the physical system in atomic units. For jellium, the corresponding parameter $\hbar=r_s^{-1/2}$ arises from wavefunction and energy scaling away from $r_s=1$.

Harmonium (or Hooke's atom) \citep{m_taut_two_1993} consists of two Coulomb-interacting electrons in a harmonic external potential. Jellium \citep{LoosGill2016} is a simple model for a solid metal. This model replaces discrete ionic cores by a uniform neutralizing positive background. Its low-density Wigner crystal limit provides a classical electrostatic lattice plus coupled zero-point vibrations. We can evaluate the accuracy of this short expansion over a larger range of densities, including densities where it has no formal small-parameter justification.

Here we determine the accuracy of the classical-plus-zero-point approximation for jellium ground-state energy per electron over a range of densities, using the Ceperley-Alder (CA) parametrization as a reference \cite{CA1980}. We then compare the harmonic and leading anharmonic approximations with the published Wigner-crystal diffusion Monte Carlo energies to determine the improvement from the next term in the expansion \cite{Azadi2022}. We finally evaluate the ratio of exact to local-density exchange for symmetry-preserving harmonium densities as we approach the classical limit.

\section{The jellium model and its connection to harmonium}

If we consider a neutral system of $N (>>1)$ electrons and a uniform positive sphere of radius $R$, we can then define $r_s$ by $4\pi r_s^3/3=1/n$, where $n$ is the electron number density. In atomic units, Gauss's law determines the electron potential inside the sphere
\begin{equation}
 v_{eb}(r)=-\frac{3N}{2R}+\frac{Nr^2}{2R^3},\qquad r<R.\label{eq:sphere}
\end{equation}
Because $N/R^3=r_s^{-3}$, the corresponding oscillator frequency is $\omega=r_s^{-3/2}$ \citep{LoosGill2016}. 

The uniformly charged positive sphere has an electrostatic self-energy \(U_{\mathrm{bb}}=3N^2/(5R)\), which is a consequence of the repulsion of the background charge with itself. This energy and the constant part of Eq.~\eqref{eq:sphere} must be considered together with the electronic terms. Although the separate electrostatic contributions diverge (per electron) in the thermodynamic limit, their divergences cancel in the neutral system. Electron--electron interactions couple the motion of electrons in the harmonic background. The independent-oscillator estimate gives a zero-point energy of \(3\omega/2=1.5r_s^{-3/2}\) per electron, whereas the coupled lattice vibrations give \(1.325r_s^{-3/2}\).

\section{Energy approximations and computational procedure}
The semiclassical (SC) expansion for the bcc crystal gives the following energies in Hartree per electron \cite{Carr1961,CarrAnharm1961,LoosGill2016}
\begin{align}
 e_\SC(r_s)&=-\frac{A}{r_s}+\frac{B}{r_s^{3/2}},\quad A=0.895930,\quad B=1.325,\label{eq:sc}\\
 e_{\SC+2}(r_s)&=e_\SC(r_s)-\frac{0.365}{r_s^2}.\label{eq:anharm}
\end{align}
The $r_s^{-1}$ term is the full neutral bcc Madelung energy, not a nearest-neighbor energy. The conventional bcc cell contains two electrons, giving $a_{\rm lat}=(8\pi/3)^{1/3}r_s$. The $r_s^{-3/2}$ term comes from the phonon zero-point sum. Carr, Coldwell-Horsfall, and Fein report $2.65r_s^{-3/2}-0.73r_s^{-2}$ in Rydbergs \cite{CarrAnharm1961}, giving the historical Hartree coefficient $B=1.325$ and the anharmonic coefficient $-0.365$. Exponentially small exchange contributions are separate from the power series. We retain these historical coefficients for the principal comparisons. The Supporting Information evaluates sensitivity to the more precise harmonic coefficient obtained from modern bcc phonon moments. Regardless, the energy improvement from the anharmonic correction persists with either coefficient. 

For the spin-unpolarized uniform electron gas, we use the Ceperley–Alder (CA) parametrization of the correlation energy per electron. Adding the kinetic and exchange contributions gives the reference total energy per electron \(e_{\mathrm{CA}}(r_s)\) \citep{CA1980,PZ1981}
\begin{equation}
 e_\CA(r_s)=\frac{1.10495}{r_s^2}-\frac{0.45817}{r_s}
 -\frac{0.1423}{1+1.0529\sqrt{r_s}+0.3334r_s}.\label{eq:pz}
\end{equation}
The first two terms are the kinetic and exchange energies, with rounded coefficients. The final term is the CA correlation energy. Note here that the Perdew–Zunger (PZ) parametrization \citep{PZ1981} agrees with CA for \(r_s\geq1\), the full range we consider here. For \(r_s<1\), PZ uses a separate expression but recovers the exact high-density limit as \(r_s\to0\).

We evaluate Eqs.~\eqref{eq:sc} and \eqref{eq:pz} on two grids: $r_s=1,1.5,\ldots,10$ and the extended grid $r_s=10,20,\ldots,200$. The signed difference is $\Delta=e_\SC-e_\CA$. Absolute energy differences are preferred to relative errors here because the reference crosses zero near $r_s=2.01$. Bisection locates intersections and a dense grid locates the positive maximum. 
\section{Results}

\subsection{Energy comparison as a function of density}

\begin{figure*}[tb]
\centering\includegraphics[width=\linewidth]{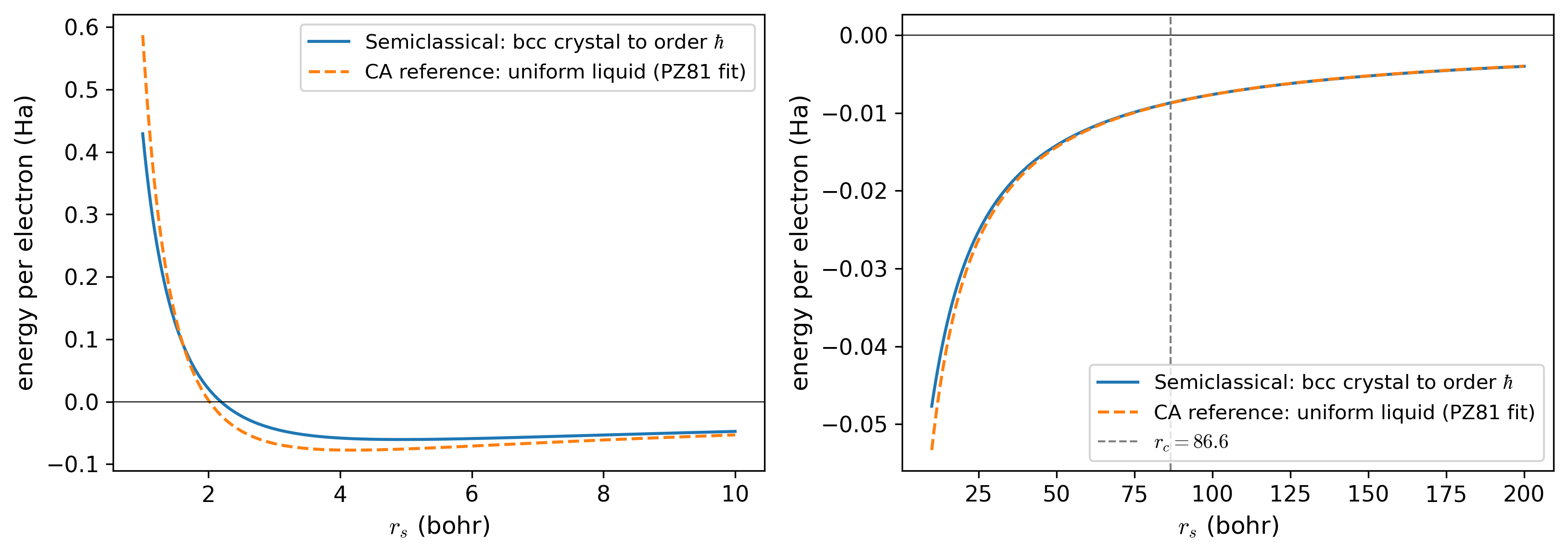}
\caption{: Ground-state energy per electron for spin-unpolarized jellium (in atomic units) as a function of the density parameter $r_s$, over two different ranges of $r_s\geq1$. This figure compares the CA reference energies to those from the semiclassical expansion to first order in Planck’s constant. The latter even mimics the stability of jellium around $r_s=4$ (the Wigner-Seitz radius of metallic sodium). Numerical differences are listed in SI.}\label{fig:energies}
\end{figure*}

Figure~\ref{fig:energies} compares the semiclassical energy with the CA reference. At $r_s=1$, the difference is $-158.08$ mHa per electron, demonstrating a substantial failure in the high-density direction. The expressions intersect at $r_s\simeq1.61$ and $108.2$. The positive difference reaches approximately 24.2 mHa at $r_s\simeq2.65$. Therefore, the small difference near the first intersection is an accidental cancellation, not a region of high accuracy. At $r_s=4$ and 10 the differences are 19.18 and 5.64 mHa, respectively. These are useful improvements on a purely classical description, but the two-term expression does not deliver uniformly small errors at metallic densities.

The extended grid shows a rapid fall in the absolute difference: 1.661 mHa at $r_s=20$, 0.2164 mHa at 50, and 0.00836 mHa at 100.

We can measure the error relative to the leading quantum correction by defining

\begin{equation}
\eta(\hbar)=\frac{|E_{\mathrm{ref}}(\hbar)-E_{\mathrm{harm}}(\hbar)|}{b \hbar},
\qquad E_{\mathrm{harm}}=a+b\hbar,\quad \hbar>0.
\label{eq:eta}
\end{equation}

For the jellium model, $E=r_s e$, $\hbar=r_s^{-1/2}$, and $b=B$, so
$\eta=|e_{\CA}-e_\SC|/(B r_s^{-3/2})$.
At $r_s=4$ and 10, $\eta$ is approximately 0.116 and 0.135, respectively.

Therefore, the energy differences are 11.6\% and 13.5\% of the harmonic contribution. This error quantifies the accuracy over the range $4\leq r_s\leq10$ relative to the quantum correction.

In the same spirit, we can define an analogous harmonic energy for harmonium at fixed $\omega$: 

\begin{equation}
E_{\mathrm{harm}}(\hbar)=3\omega^2R_{\mathrm{cl}}^2+
\frac{3+\sqrt{3}}{2}\omega \hbar,\qquad R_{\mathrm{cl}}=(4\omega^2)^{-1/3}.
\label{eq:harmonium_energy}
\end{equation}
The center-of-mass modes and relative radial mode determine its linear coefficient. Equation~\eqref{eq:eta} provides a measure for comparisons with exact harmonium energies.

\subsection{Jellium at fixed density and variable Planck constant}

Applying the coordinate scaling of Li and Li (Sec.~II.A, Eq.~(2) of Ref.~\citep{LiLi2025}) 
to both the electrons and the neutralizing background gives the jellium identity derived in Sec.~S1 of the Supporting Information,
\begin{equation}
    e(1,\hbar)=r_s\,e(r_s,1),
    \qquad \hbar=r_s^{-1/2}.
    \label{eq:jellium-scaling}
\end{equation}
This relation holds at every density. The first-order crystal
expansion is asymptotic as $\hbar\to0$.
Plotting \(r_s e\) against \(\hbar\) describes jellium with its Coulomb potential and positive background fixed at \(r_s=1\), while Planck’s constant decreases from its physical value toward zero.

\begin{figure}[!htbp]
\centering\includegraphics[width=\linewidth]{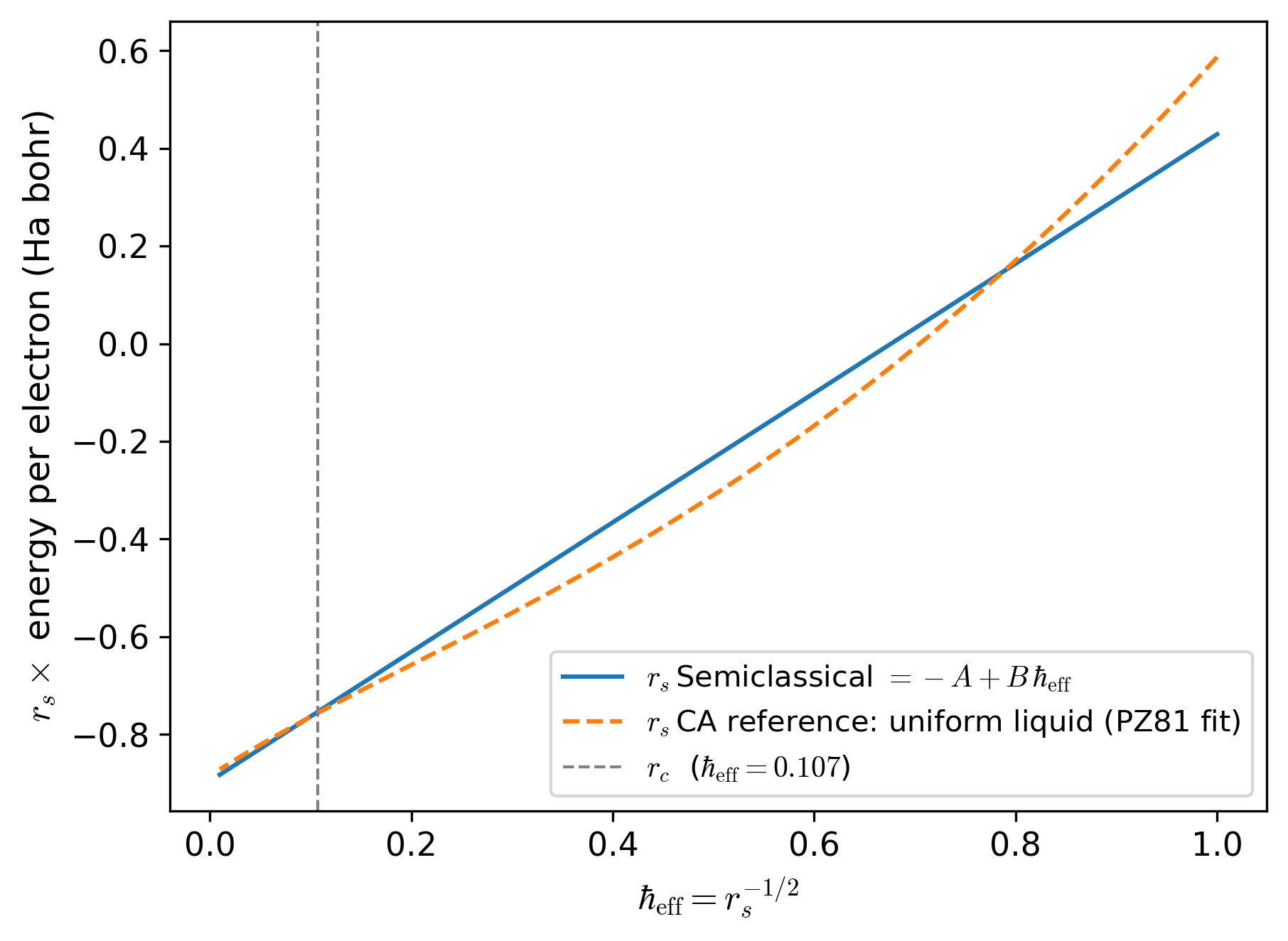}
\caption{How the ground-state energy per electron of spin-unpolarized jellium at fixed density ($r_s=1$) changes as Planck’s constant is scaled down from its quantum value 1 to its classical value 0. The solid line is the semiclassical approximation to first order in Planck’s constant, and the dashed line is the right-hand side of Eq. \eqref{eq:scaledpz}, the scaled spin-unpolarized CA reference. The vertical line marks $\hbar_c=1/\sqrt{86.6}\simeq0.1075$,
corresponding to the transition density reported by Azadi and
Drummond~\cite{Azadi2022}.}
\label{fig:scaled}
\end{figure}

Multiplying Eq.~\eqref{eq:sc} by $r_s$ produces the form of Eq.~\eqref{eq:generic}. The reference can also be expressed without $r_s$:
\begin{equation}
 r_s e_\CA=1.10495\hbar^2-0.45817-\frac{0.1423}{\hbar^2+1.0529\hbar+0.3334}.\label{eq:scaledpz}
\end{equation}
Expanding the scaled CA energy about $\hbar=0$ yields
\begin{equation}
\begin{aligned}
r_s e_{\mathrm{CA}}
 &= a_{\mathrm{CA}} + b_{\mathrm{CA}}\hbar + O(\hbar^2) \\
 &= -0.884985 + 1.347910\,\hbar + O(\hbar^2).
\end{aligned}
\label{eq:ca-small-hbar}
\end{equation}
The corresponding coefficients in the semiclassical crystal
expansion are $-A=-0.895930$ and $B=1.325$.
Figure~\ref{fig:scaled} displays the scaled jellium energy in the same effective-Planck-constant convention that we used for harmonium. Importantly, the near-linearity of the reference over part of this interval is an empirical observation, not a consequence of Eq.~\eqref{eq:scaledpz} being linear.

\subsection{Harmonium total-energy comparison}
\begin{figure*}[!t]
    \centering
    \includegraphics[width=\linewidth]
    {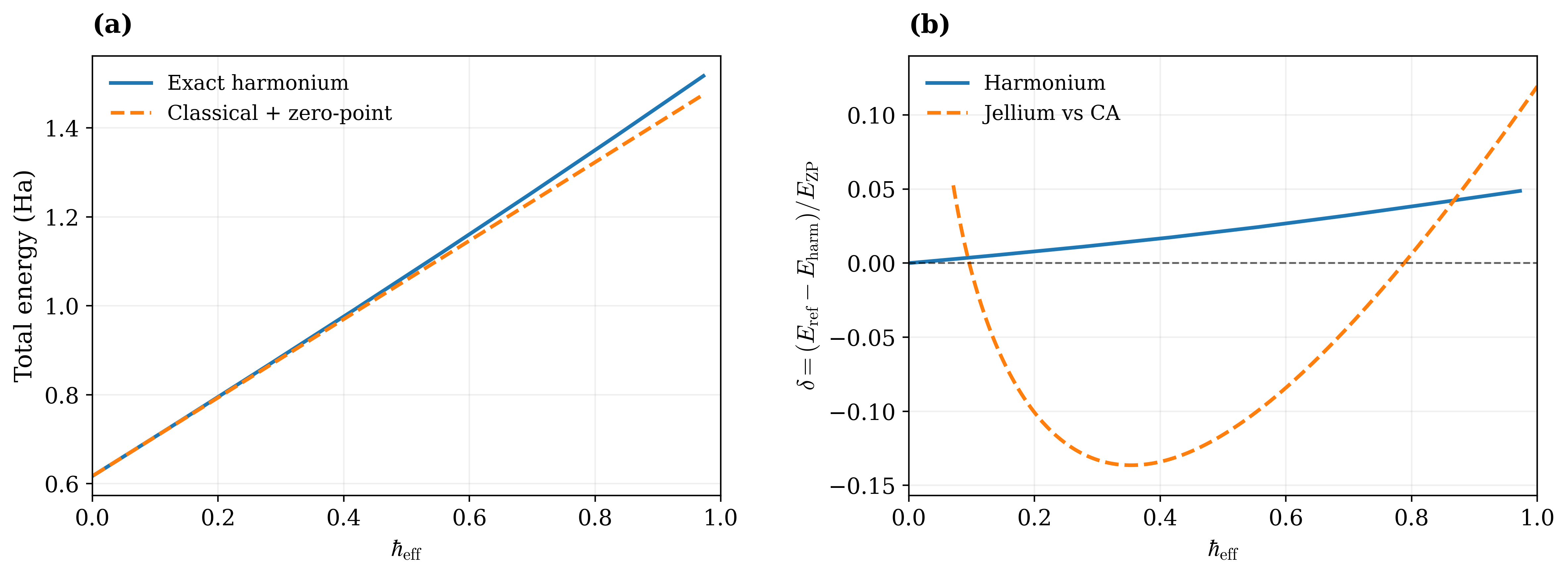}
    \caption{
(a) How the ground-state energy of symmetry-unbroken harmonium at $\omega=0.373$ changes as Planck’s constant is scaled down from the quantum value 1 to the classical value 0. 
(b) Signed residuals normalized by the harmonic zero-point
contribution, $E_{\mathrm{ZP}}=b\hbar$ for harmonium and
$E_{\mathrm{ZP}}=Br_s^{-3/2}$ per electron for jellium.
The references are tabulated exact harmonium energies and
the CA parametrization for jellium over
$1\le r_s\le200$, using $B=1.325$.
Positive residuals indicate an underestimate by the harmonic
approximation. The jellium zero crossings mark intersections
with the fitted reference.
}
    \label{fig:harmonium_jellium_comparison}
\end{figure*}

We apply Eq.~\eqref{eq:eta} to 46 existing exact energies for harmonium at $\omega=0.373$ over the interval of $0.00155936\le \hbar\le0.972438$, taken from the harmonium calculation \cite{Woods2026}. The harmonic expression has $a=0.616908113$ Ha and $b=0.882527476$ Ha. Figure ~\ref{fig:harmonium_jellium_comparison} compares these energies and the normalized residual with jellium.

To retain the direction of the discrepancy, we can use the signed
counterpart of Eq.~(6),
$\delta=(E_{\mathrm{ref}}-E_{\mathrm{harm}})/E_{\mathrm{ZP}}$,
so that $\eta=|\delta|$. Here, we use total energies for harmonium and energies per electron for jellium, with the zero-point contribution expressed by the same convention. Note that the ratio is unchanged by the jellium energy scaling of Li and Li \citep{LiLi2025}, since the numerator and denominator pick up the same factor of $r_s$. Positive values in this convention indicate that the
harmonic approximation lies below the reference energy.
Here $E_{\mathrm{ZP}}=b\hbar$ for harmonium and
$E_{\mathrm{ZP}}=Br_s^{-3/2}$ per electron for jellium.
Positive residuals in (b) indicate that the harmonic approximation
underestimates the reference energy.

At $\hbar=0.972438$, the exact and harmonic energies are 1.516900348 and 1.475111053 Ha, respectively. The absolute difference is 41.7893 mHa, corresponding to 4.8694\% of the harmonic contribution and 2.755\% of the exact total energy. Figure ~\ref{fig:harmonium_jellium_comparison}(b) shows that the
harmonium residual increases smoothly and remains positive,
whereas the jellium residual changes sign and is non-monotonic.
The magnitude of the deviation reaches approximately 14\%
of the harmonic zero-point contribution in the displayed
jellium comparison. The two zero crossings are evidence of
cancellation between the semiclassical expression and the
CA reference, rather than uniform accuracy. At the smallest effective \(\hbar\) for jellium, \(\hbar=1/\sqrt{200}\), the signed residual is \(+5.25\%\) of the harmonic zero-point energy. This upturn arises because the scaled CA and crystal energies differ by \(a_{\mathrm{CA}}+A=0.010945\) at \(\hbar=0\), while the normalization \(B\hbar\) vanishes. If the reference reproduces both crystal coefficients, the difference between the scaled reference and harmonic energies is \(O(\hbar^2)\). Dividing by \(B\hbar\) gives a normalized residual energy that vanishes as \(O(\hbar)\). The comparison distinguishes a small, smoothly varying harmonium correction from the more pronounced reference-dependent deviations in jellium. The magnitude of the normalized residual is below 4.87\% at every sampled harmonium point. We quantify the accuracy of the first-order expression almost up to the value $\hbar=1$.

\subsection{Effect of the anharmonic correction}

\begin{figure}[!tbp]
\centering\includegraphics[width=\linewidth]{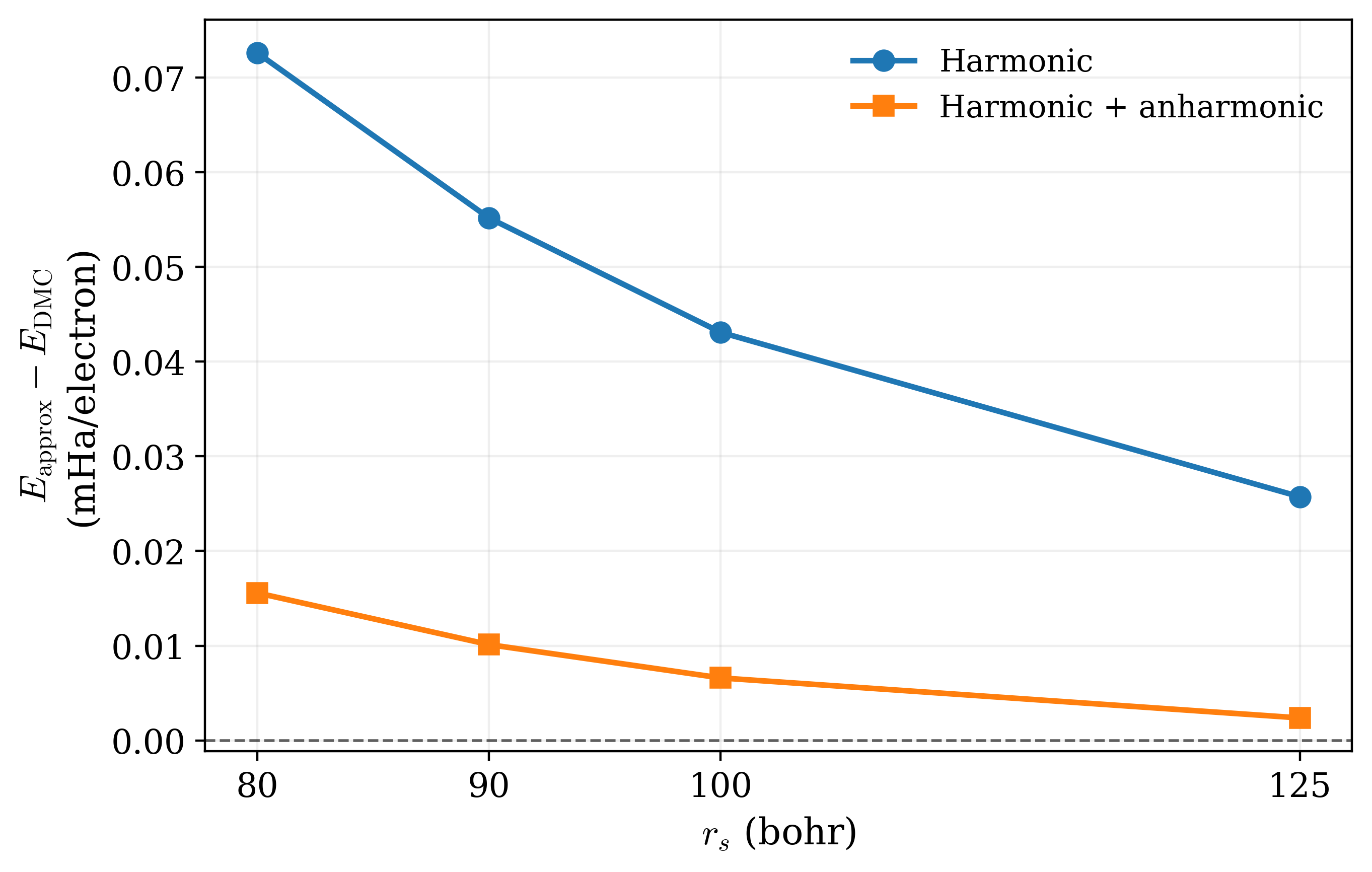}
\caption{Signed residuals $e_{\mathrm{approx}}-e_{\mathrm{DMC}}$ for the harmonic and harmonic-plus-anharmonic crystal energies. The DMC data are from Table V of Azadi and Drummond.\cite{Azadi2022}}
\label{fig:dmc}
\end{figure}

We compare the semiclassical energies with the ferromagnetic Wigner-crystal diffusion Monte Carlo (DMC) energies in Table V of Azadi and Drummond \cite{Azadi2022}. The data at $r_s=80,90,100$, and $125$ were extrapolated to zero time step and infinite system size. Adding the leading anharmonic correction, $-0.365/r_s^2$, reduces the mean absolute deviation from 0.0492 to 0.00867 mHa per electron (Fig.~\ref{fig:dmc}). The anharmonic correction improves agreement at all four sampled densities, reducing the mean absolute deviation by a factor of 5.7. The remaining differences may reflect higher-order contributions, uncertainty in the expansion coefficients, and systematic errors in the DMC reference. The Supporting Information reports sensitivity to the harmonic coefficient and the limitations of four-point residual extrapolations.

\subsection{Low-density limits of the reference}
The CA parametrization has the form of the low-density expansion but does not reproduce its exact crystal coefficients. The scaled energy approaches \(-0.884985\), compared with the crystal Madelung value \(-0.895930\). As a consequence, the particularly close agreement near \(r_s=100\) does not directly measure the truncation error of the semiclassical expansion. The parametrization nevertheless provides a useful reference for assessing its accuracy over the considered density range.

Near crystallization, the reported paramagnetic fluid minus ferromagnetic crystal differences at 80 and 100 are about $-0.0050$ and $+0.0072$ mHa. The fluid entries were not extrapolated to zero time step, so these are indicative comparisons. The reported transition is $r_c=86.6$ \cite{Azadi2022}. Separately, the CA fit lies above the newer fluid values by about 0.0865 mHa at $r_s=30$ and 0.0275 mHa at 100. We therefore preserve the fit for the principal test while recognizing reference-fit and phase contributions when the residual becomes very small.

\begin{figure*}[!t]
\centering
\includegraphics[width=\linewidth]{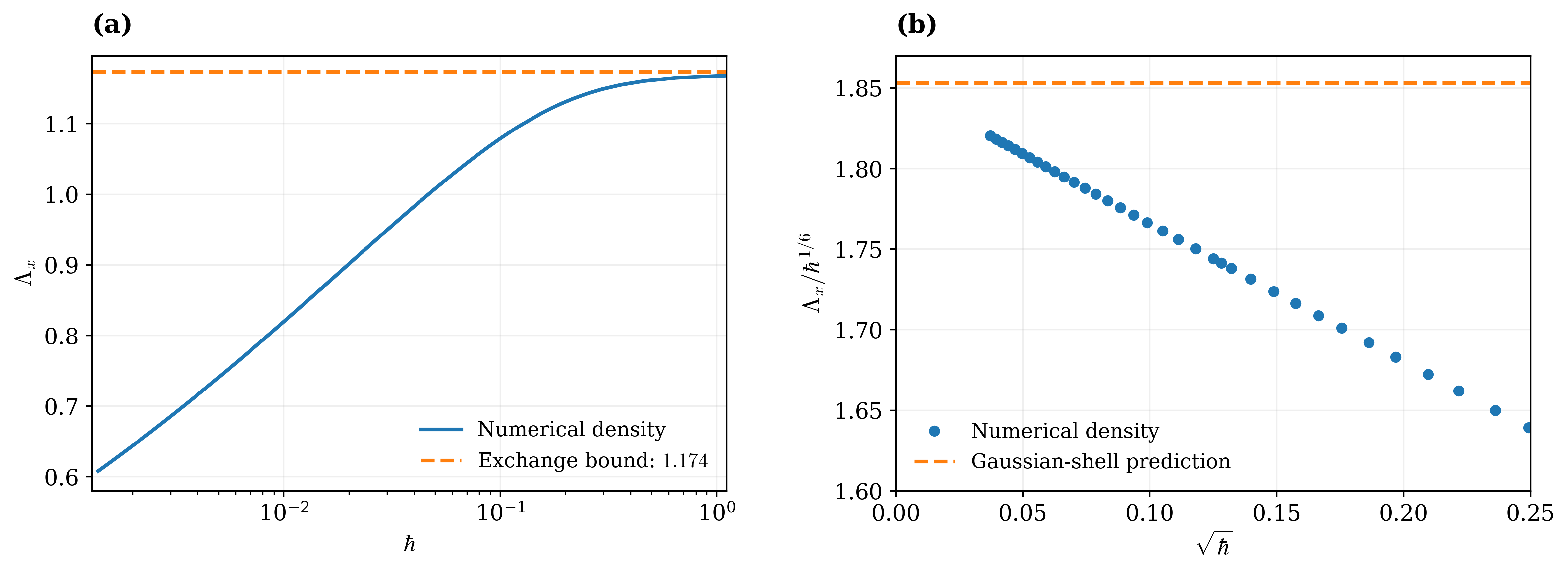}
\caption{
Exchange-energy ratio of Eq (11)
(a) and its scaled small-$h$ behavior (b).
The dashed lines indicate the two-electron exchange bound
$\Lambda_x\leq1.174$ in (a) and the Gaussian-shell prediction
$\Lambda_x/\hbar^{1/6}\to1.8530645$ in (b).
}
\label{fig:exchange}
\end{figure*}

\section{Exchange bound in the classical limit of harmonium}

Lieb and Oxford established a lower bound on the Coulomb
energy~\cite{LiebOxford1981}. For spin-unpolarized two-electron
harmonium, we examine the tight exchange bound derived by Perdew
\textit{et al.}~\cite{PRSB2014},We also examine the integrated exchange bound for a
spin-unpolarized two-electron density,
\begin{equation}
E_x[n] \geq 1.174 E_x^{\mathrm{LDA}}[n],
\qquad
\Lambda_x[n]
=\frac{E_x[n]}{E_x^{\mathrm{LDA}}[n]}
\leq 1.174,
\end{equation}
where both exchange energies are negative.
For a doubly occupied Kohn--Sham spatial orbital,
$E_x[n]=-E_H[n]/2$ exactly.

We evaluate both exchange energies on 51
symmetry-preserving harmonium densities at fixed
$\omega=0.373$, with the Coulomb interaction coefficient
equal to one. Here $\hbar$ denotes the adjustable Planck
constant in fixed atomic units, with physical value
$\hbar=1$. The sampled values span
$0.00138910\leq\hbar\leq1.10260610$.
All of the sampled densities satisfy the bound. The exchange
ratio decreases from 1.16811 at the largest $\hbar$ to
0.60803 at the smallest, moving away from saturation toward the classical limit. Computational details and
numerical checks of these results are provided in the Supporting Information.

This behavior is consistent with the limiting spherical-shell
density. The classical shell radius is
$R_{\mathrm{cl}}=(4\omega^2)^{-1/3}$, and exact exchange
approaches the finite value
$-1/R_{\mathrm{cl}}=-0.82254415$ Ha.
In contrast, the shell width decreases as $\hbar^{1/2}$,
giving the LDA exchange behavior established by
Li and Li,\cite{LiLi2025}
\begin{equation}
E_x^{\mathrm{LDA}}\propto-\hbar^{-1/6}.
\end{equation}
Consequently, $\Lambda_x\propto\hbar^{1/6}\to0$.
The numerical results support this asymptotic behavior:
strong correlation in symmetry-preserving harmonium does
not imply saturation of the two-electron exchange bound.

The Gaussian-shell density of Li and Li \cite{LiLi2025} also specifies the leading amplitude. At $\omega=0.373$, it gives
\begin{equation}
E_x^{\mathrm{LDA}}\sim-0.443883\,\hbar^{-1/6}\ {\rm Ha},
\qquad \Lambda_x\sim 1.85306\,\hbar^{1/6}.
\label{eq:prefactor}
\end{equation}
Extrapolations of $\Lambda_x/\hbar^{1/6}$ over the smallest 3, 5, 8, and 10 sampled values give 1.85280--1.85289, within 0.015\% of the predicted amplitude. The Supporting Information gives the derivation and numerical limitations. Figure~\ref{fig:exchange} shows the ratio and its scaled approach to this limit.

\section{Discussion and conclusions}
The effective-$\hbar$ mapping places harmonium and jellium
within a common frame. After the appropriate energy scaling, each has a finite classical contribution
followed by a zero-point term that is linear in
$\hbar$. In both harmonium and jellium, symmetry-preserving and symmetry-broken descriptions are expected \citep{Woods2026} to approach the same classical energy as \(\hbar\to0\), with the comparison for jellium in terms of the scaled energy per electron. In the harmonium limit, the electrons become localized relative to one another while the exact singlet density remains spherical. Azadi and Drummond \citep{Azadi2022} report that bulk jellium undergoes a first-order quantum phase transition from a fluid to a Wigner crystal at finite \(r_s\) ($86.6(7)$).
The harmonic potential inside a uniformly charged sphere
motivates the connection, but the jellium zero-point
coefficient is determined by collective lattice vibrations.

For harmonium at $\omega=0.373$, the classical-plus-zero-point
approximation closely follows the exact total energy over
the 46 sampled points spanning
$0.00155936\leq \hbar\leq0.972438$. Its deviation remains below
$4.87\%$ of the harmonic quantum correction throughout
this sample. At the largest $h$ that we have sampled, the deviation
is $41.79$~mHa, or $2.755\%$ of the exact total energy.
As a result, the leading expansion remains useful close to the physical value $h=1$, well beyond
the immediate neighborhood of the classical limit.

The jellium comparison shows a more variable accuracy.
Relative to the CA parametrization, the harmonic
expression captures much of the quantum correction over
the tested density range, but its signed residual is
nonmonotonic and changes sign. We normalize by the zero-point
contribution to make this behavior explicit and avoid the
ambiguity of relative total-energy errors near a zero of
the reference energy. The crossings with CA are
agreements at particular densities, rather than evidence
of uniform accuracy or exact asymptotic coefficients.
The CA comparison consequently serves as a limited-range
assessment, while the independent crystal DMC calculations
test the expansion against a distinct numerical reference.

For the four ferromagnetic bcc DMC benchmarks over
$80\leq r_s\leq125$, adding the published leading
anharmonic correction improves agreement at every sampled
density. With the historical harmonic coefficient
$B=1.325$, the mean absolute deviation decreases from
$0.0492$ to $0.00867$~mHa per electron.
This improvement persists under the harmonic-coefficient
sensitivity check, although the remaining residuals change.
These results support the practical value of the next
term over the benchmark interval.

The exchange analysis provides a complementary lesson
about the classical limit. For symmetry-preserving
harmonium densities, exact exchange approaches the finite
shell value $-1/R_{\mathrm{cl}}$, whereas local-density
exchange diverges as $-\hbar^{-1/6}$. As the shell narrows, the exchange ratio falls like \(\hbar^{1/6}\), moving farther below the two-electron bound. Strong correlation alone does not imply proximity to that
bound.

These results show that a short semiclassical
expansion can indeed retain useful energy accuracy beyond its
strict asymptotic domain, while its residuals and
density-functional consequences remain system dependent.
Limited-range agreement, recovery of asymptotic
coefficients, and satisfaction of exact exchange constraints
provide distinct tests. For jellium and harmonium,  and perhaps more
generally, the classical ground-state energy and 
its zero-point harmonic vibrational energy account
for much of the ground-state energy, even when the 
classical limit offers no guarantee of accuracy, as 
for real valence electrons. (In a different semiclassical
limit \citep{Perdew2006,CSPB}, local density approximations become 
exact.) For these systems, however, the classical configuration and its zero-point motion account for much of the ground-state energy even where the classical limit alone offers no guarantee of accuracy.

\section*{Data Availability}
All data and codes can be made available per reasonable request. The corresponding author is Cody Woods (cwoods7@tulane.edu)
\section*{Conflicts of Interest}
The authors declare no conflicts of interest.

\begin{acknowledgements}
JPP was supported by the National Science Foundation under grant no.
DMR-2426275 and CHE-2533416, and by the
Department of Energy under grant no. DE-SC0023356.
GB was supported by DMR-2426275. CHW was 
supported by DE-SC0023356.   
\end{acknowledgements}
\FloatBarrier
\bibliography{Ref}

\end{document}


\title{Supporting Information: How Accurate Is the Semiclassical Expansion to First Order in Planck’s
Constant for the Energy Far from the Classical Limit?}

\author{Cody H. Woods}
\affiliation{Department of Physics and Engineering Physics,
Tulane University, New Orleans, Louisiana 70118, USA}

\author{Griffin Barnett}
\affiliation{Department of Physics and Engineering Physics,
Tulane University, New Orleans, Louisiana 70118, USA}

\author{John P. Perdew}
\affiliation{Department of Physics and Engineering Physics,
Tulane University, New Orleans, Louisiana 70118, USA}

\date{\today}

\maketitle

\setcounter{section}{0}
\setcounter{table}{0}
\setcounter{figure}{0}
\setcounter{equation}{0}

\renewcommand{\thesection}{S\arabic{section}}
\renewcommand{\thetable}{S\arabic{table}}
\renewcommand{\thefigure}{S\arabic{figure}}
\renewcommand{\theequation}{S\arabic{equation}}

\providecommand{\theHsection}{}
\providecommand{\theHtable}{}
\providecommand{\theHfigure}{}
\providecommand{\theHequation}{}

\renewcommand{\theHsection}{supp.\arabic{section}}
\renewcommand{\theHtable}{supp.\arabic{table}}
\renewcommand{\theHfigure}{supp.\arabic{figure}}
\renewcommand{\theHequation}{supp.\arabic{equation}}

\section{Jellium energy comparison}

We use the same dimensionless Planck parameter \(\hbar\) as in the main article. For jellium, \(\hbar=r_s^{-1/2}\).
Table~\ref{tab:energies} lists values for the comparison
in Fig.~1 of the main article. Here SC refers to the semiclassical approximation and CA denotes the Ceperley–Alder \citep{CA1980} reference for the spin-unpolarized electron gas. The table reports \(\Delta=e_{\mathrm{SC}}-e_{\mathrm{CA}}\). The signed normalized residual in Fig. 3(b) of the main article is therefore \(\delta=-\Delta/(B r_s^{-3/2})\), with both energies expressed in the same units. At \(r_s=200\), \(\Delta=-0.0246\) mHa per electron gives \(\delta=+5.25\%\) using the unrounded energies.
\begin{table}[!h]
\centering
\small
\setlength{\tabcolsep}{4pt}
\caption{Selected semiclassical and CA energies in Ha
per electron. The last column gives
$\Delta=e_{\SC}-e_{\CA}$ in mHa per electron.}
\label{tab:energies}
\begin{tabular}{rrrrr}
\toprule
$r_s$ & $\hbar$ & $e_{\SC}$ & $e_{\CA}$ & $\Delta$\\
\midrule
1   & 1.000000 &  0.429070 &  0.587148 & -158.0779\\
1.5 & 0.816497 &  0.123952 &  0.134632 &  -10.6800\\
2   & 0.707107 &  0.020493 &  0.002061 &   18.4320\\
2.5 & 0.632456 & -0.023171 & -0.047153 &   23.9826\\
4   & 0.500000 & -0.058358 & -0.077537 &   19.1795\\
5   & 0.447214 & -0.060674 & -0.075775 &   15.1006\\
8   & 0.353553 & -0.053434 & -0.061420 &    7.9862\\
10  & 0.316228 & -0.047693 & -0.053336 &    5.6431\\
20  & 0.223607 & -0.029983 & -0.031644 &    1.6610\\
50  & 0.141421 & -0.014171 & -0.014387 &    0.2164\\
100 & 0.100000 & -0.007634 & -0.007643 &    0.0084\\
200 & 0.070711 & -0.004011 & -0.003987 &   -0.0246\\
\bottomrule
\end{tabular}
\end{table}

\subsection{Coordinate scaling at fixed density}

We can let $e(r_s,\hbar)$ denote the ground-state energy per electron of
neutral jellium in fixed atomic units, with $r_s$ in bohr.
Starting at $\hbar=1$, define $\mathbf{r}_i=r_s\mathbf{x}_i$ and scale
the uniform positive background along with the electrons. The volume
in the scaled coordinates is $V/r_s^3$, so the Wigner-Seitz radius
of the scaled system is 1.

Since $\nabla_{\mathbf{r}_i}=r_s^{-1}\nabla_{\mathbf{x}_i}$, the
kinetic energy operator picks up a factor of $r_s^{-2}$. Each Coulomb
term acquires a factor $r_s^{-1}$, including the electron-background
interaction and the background self-energy. In the scaled
coordinates, the Hamiltonian would then be
$r_s^{-2}T_{\mathbf{x}}+r_s^{-1}V_{\mathrm{C},\mathbf{x}}$,
where $T_{\mathbf{x}}=-\tfrac12\sum_i\nabla_{\mathbf{x}_i}^2$.
Multiplying by $r_s$ gives
$r_s^{-1}T_{\mathbf{x}}+V_{\mathrm{C},\mathbf{x}}$.
This is the Hamiltonian at unit Wigner--Seitz radius with
$\hbar^2=r_s^{-1}$. Its ground-state energy per electron therefore
satisfies $e(1,\hbar)=r_s e(r_s,1)$ for every $r_s>0$.

\section{Wigner-crystal benchmark and residual fits}

Table~\ref{tab:dmc} displays the DMC energies and the signed
residuals that are plotted in Fig.~4 of the main article.

\begin{table}[tb]
\centering
\small
\setlength{\tabcolsep}{4pt}
\caption{Crystal DMC energies and signed approximation errors,
all in mHa per electron. The DMC data are from Table V of
Azadi and Drummond.\cite{Azadi2022} Parentheses reproduce
the reported DMC uncertainty in the last digits.}
\label{tab:dmc}
\begin{tabular}{rrrr}
\toprule
$r_s$ & DMC & $e_{\SC}-e_{\mathrm{DMC}}$
& $e_{\SC+2}-e_{\mathrm{DMC}}$\\
\midrule
80  & $-9.41999(9)$ & 0.072609 & 0.015578\\
90  & $-8.4581(1)$  & 0.055181 & 0.010119\\
100 & $-7.6774(1)$  & 0.043100 & 0.006600\\
125 & $-6.24508(6)$ & 0.025733 & 0.002373\\
\bottomrule
\end{tabular}
\end{table}

We examine $y=r_s^2(e_{\mathrm{DMC}}-e_{\SC})$ against
$\hbar=r_s^{-1/2}$. At $r_s=80,90,100$, and $125$,
respectively, $y$ is $-0.464696$, $-0.446964$,
$-0.431000$, and $-0.402075$.
An unweighted straight-line fit gives an intercept
$-0.15083$, while a quadratic gives $-0.17909$,
compared with the theoretical coefficient $-0.365$.
For both fits we use \(e_{\mathrm{DMC}}-e_{\mathrm{SC}}\), which has the opposite sign to the residual in Table ~\ref{tab:dmc}. The intercept obtained from these four densities depends on the fit form and on the leading coefficients subtracted before fitting. In particular, use of \(B=1.325\) leaves a contribution proportional to \((B_{\mathrm{precise}}-1.325)\sqrt{r_s}\) in the scaled residual energy (Sec. S4). The four-point fits therefore do not independently determine the asymptotic anharmonic coefficient.

\FloatBarrier
\section{Harmonium exchange calculations}

\subsection{Density sample and coordinate convention}

The calculations use 51 terminating-polynomial
harmonium density tables at fixed confinement frequency
$\omega=0.373$ and Coulomb interaction coefficient one.
The adjustable Planck parameter in the kinetic
operator $-\hbar^2\nabla^2/2$ has physical value one
in the fixed atomic-unit convention.
The tabulated special values span
\[
0.0013890997\leq\hbar\leq1.1026061001.
\]
We integrated each density at the tabulated value of \(\hbar\), without interpolation.

The spherical total density $n_{\hbar}(r)$ is normalized
to two electrons:
\begin{equation}
4\pi\int_0^\infty r^2n_{\hbar}(r)\,dr=2.
\end{equation}
When converting from the ordinary-Planck-constant
coordinates of the source tables, the Li-Li scaling
gives\cite{LiLi2025}
\begin{equation}
n_{\hbar}(r)
=\hbar^{-6}n_1\!\left(\frac{r}{\hbar^2}\right).
\end{equation}
The coordinate conversion is applied once, and both exchange
energies are evaluated on the same physical-coordinate
density. No additional explicit factor of $\hbar$ multiplies
either exchange integral.

\subsection{Exchange-energy evaluation}

For a spin-unpolarized two-electron density represented
by a doubly occupied Kohn-Sham spatial orbital,
\begin{equation}
E_x[n]=-\frac12 E_H[n].
\end{equation}
For a spherical density, define the enclosed electron number
\begin{equation}
Q(r)=4\pi\int_0^r n(s)s^2\,ds.
\end{equation}
The Hartree energy can then be evaluated as
\begin{equation}
E_H[n]=4\pi\int_0^\infty r n(r)Q(r)\,dr.
\end{equation}
The spin-unpolarized LDA exchange energy is
\begin{equation}
\begin{aligned}
E_x^{\mathrm{LDA}}[n]
&=-4\pi C_x\int_0^\infty r^2n(r)^{4/3}\,dr,\\
C_x&=\frac34\left(\frac3\pi\right)^{1/3}.
\end{aligned}
\end{equation}
The tabulated densities are integrated using piecewise-linear
radial interpolation without renormalization.

The ratio
\begin{equation}
\Lambda_x=\frac{E_x}{E_x^{\mathrm{LDA}}}
\end{equation}
is compared with the rounded two-electron bound 1.174.
The minimum sampled ratio is 0.6080280 at the smallest
$\hbar$, and the maximum is 1.1681055 at the largest.
The maximum remains approximately 0.50\% below the bound.

\subsection{Classical energy and thin-shell limit}

For two electrons at opposite points of a sphere of radius
$R$, the classical potential energy is
\begin{equation}
V(R)=\omega^2R^2+\frac{1}{2R}.
\end{equation}
Minimization gives
\begin{equation}
\begin{aligned}
R_{\mathrm{cl}}&=(4\omega^2)^{-1/3},\\
E_{\mathrm{cl}}&=3\omega^2R_{\mathrm{cl}}^2.
\end{aligned}
\end{equation}
The center-of-mass motion contributes three oscillator
modes of frequency $\omega$, and the relative radial mode
has frequency $\sqrt3\,\omega$. Rotations of the classical
axis have zero restoring force. The resulting leading
energy expansion is
\begin{equation}
\begin{aligned}
E(\hbar)
&=3\omega^2R_{\mathrm{cl}}^2\\
&\quad+\frac{3+\sqrt3}{2}\omega\hbar
+O(\hbar^2).
\end{aligned}
\end{equation}

The symmetry-preserving total electron density approaches a
spherical shell normalized to two electrons. Its Hartree energy
approaches $2/R_{\mathrm{cl}}$, so
\begin{equation}
E_x\longrightarrow-\frac{1}{R_{\mathrm{cl}}}
=-0.82254415\ \mathrm{Ha}.
\end{equation}
For a normalized shell of width $\sigma$, the density
amplitude scales as $\sigma^{-1}$ and its occupied volume
as $\sigma$. Therefore,
\begin{equation}
\int n^{4/3}\,d^3r\propto\sigma^{-1/3}.
\end{equation}
With $\sigma\propto\hbar^{1/2}$, this gives
\begin{equation}
\begin{aligned}
E_x^{\mathrm{LDA}}&\propto-\hbar^{-1/6},\\
\Lambda_x&\propto\hbar^{1/6}\longrightarrow0.
\end{aligned}
\end{equation}
This argument concerns a limit of regular densities;
the singular delta-shell is not inserted directly into
the nonlinear LDA functional.

\subsection{Asymptotic fits and numerical checks}

Linear fits of $E_x$ against $\sqrt{\hbar}$ using the
smallest 3, 5, 8, and 10 sampled values give intercepts
between $-0.82254394$ and $-0.82254392$ Ha, within
$2.4\times10^{-7}$ Ha of the predicted shell limit.
Log--log fits of $-E_x^{\mathrm{LDA}}$ against $\hbar$
give power-law magnitudes between 0.166763 and 0.166815,
close to $1/6$. Linear extrapolations of
$\Lambda_x/\hbar^{1/6}$ against $\sqrt{\hbar}$ give
intercepts between 1.85280 and 1.85289.
These finite-window fits support the predicted asymptotic
behavior but do not provide rigorous extrapolation errors.

The integrated electron number differed from two by at most \(1.99\times10^{-6}\). Using every second radial grid point changed \(\Lambda_x\) by at most \(2.34\times10^{-6}\).
As a note, these checks assess the stability of radial integration. They do not bound errors in constructing the source densities or contributions from tails beyond their finite
radial support, which are omitted.

The calculation tests integrated Kohn--Sham exchange on
a discrete density sample. It does not establish a
continuous-in-$\hbar$ numerical bound or a pointwise bound
on the exchange-energy density.

\section{Sensitivity to the harmonic coefficient}

The principal comparisons retain the historical $B=1.325$.
The bcc mean phonon frequency reported by Baiko, Potekhin,
and Yakovlev gives
$\langle\omega/\omega_p\rangle=0.5113875$.\cite{Baiko2001}
Since $\omega_p=\sqrt{3}r_s^{-3/2}$, the zero-point
coefficient is
\begin{equation}
\begin{aligned}
B_{\mathrm{precise}}
&=\frac{3\sqrt{3}}{2}(0.5113875)\\
&=1.32862370.
\end{aligned}
\end{equation}
Using this coefficient and $A=0.895929255682$, while
retaining $-0.365/r_s^2$, gives the residuals in
Table~\ref{tab:coefficient-sensitivity}.

The next term improves agreement at all four densities
with either harmonic coefficient. At $r_s=100$, changing
$B$ alone shifts the energy by 0.003624 mHa per electron.
This sensitivity matters for the small residual after
the anharmonic correction. The four-point fitted intercepts
reported above use the historical coefficient throughout.

\begin{table}[tb]
\centering
\small
\setlength{\tabcolsep}{4pt}
\caption{Sensitivity to refined Madelung and harmonic
coefficients. Signed errors in mHa per electron relative
to the same ferromagnetic DMC energies.
MAD denotes the mean absolute deviation.}
\label{tab:coefficient-sensitivity}
\begin{tabular}{lrr}
\toprule
$r_s$ & Harmonic & With anharmonic term\\
\midrule
80  & 0.077682 & 0.020651\\
90  & 0.059433 & 0.014371\\
100 & 0.046731 & 0.010231\\
125 & 0.028332 & 0.004972\\
\midrule
MAD & 0.053045 & 0.012556\\
\bottomrule
\end{tabular}
\end{table}

\section{Gaussian-shell exchange amplitude}

Following Li and Li,\cite{LiLi2025} write the leading
shell density as
\begin{equation}
n_{\hbar}(r)\sim
\frac{2}{4\pi R^2}
\sqrt{\frac{a}{\pi\hbar}}\,
\exp\!\left[-\frac{a(r-R)^2}{\hbar}\right],
\end{equation}
where
\begin{equation}
\begin{aligned}
a&=(3-\sqrt{3})\omega,\\
R&=(4\omega^2)^{-1/3}.
\end{aligned}
\end{equation}
Replacing the smooth radial volume factor by $R^2$
in the leading narrow-shell integral gives
\begin{equation}
E_x^{\mathrm{LDA}}\sim-K\hbar^{-1/6},
\end{equation}
with
\begin{equation}
\begin{aligned}
K&=C_x\,2^{4/3}(4\pi R^2)^{-1/3}\\
&\quad\times
\left(\frac{a}{\pi}\right)^{1/6}\frac{\sqrt{3}}{2}.
\end{aligned}
\end{equation}
Since $E_x\to-1/R$, the ratio satisfies
\begin{equation}
\lim_{\hbar\to0}
\frac{\Lambda_x}{\hbar^{1/6}}
=\frac{1}{RK}.
\end{equation}
At $\omega=0.373$,
\begin{equation}
\begin{aligned}
K&=0.44388317,\\
\frac{1}{RK}&=1.85306453.
\end{aligned}
\end{equation}

The extrapolations in Sec. S3.D give \(1.85280\)–\(1.85289\), within \(0.015\%\) of the Gaussian-shell prediction, \(1.85306453\).

\bibliographystyle{aipnum4-2}
\bibliography{Ref}